\documentclass[aps,prl,reprint,amsmath,amssymb,superscriptaddress,longbibliography]{revtex4-2}
\usepackage{amsthm}
\usepackage{microtype}
\usepackage{xcolor}
\usepackage[colorlinks=true,linkcolor=blue,anchorcolor=blue,citecolor=red,urlcolor=magenta,pdfusetitle]{hyperref}

\newtheorem{theorem}{Theorem}
\newtheorem{lemma}[theorem]{Lemma}
\newtheorem{corollary}[theorem]{Corollary}

\theoremstyle{definition}
\newtheorem{definition}[theorem]{Definition}
\newtheorem{example}[theorem]{Example}
\DeclareMathOperator{\SR}{SR}
\DeclareMathOperator{\Tr}{Tr}
\newcommand{\C}{\mathbb C}
\newcommand{\g}{\mathbf{g}}
\newcommand{\bra}[1]{\langle #1\rvert}
\newcommand{\ket}[1]{\lvert #1\rangle}
\newcommand{\ketbra}[1]{\ket{#1}\bra{#1}}
\newcommand{\ASep}{\mathcal{ASEP}}
\newcommand{\APPT}{\mathcal{APPT}}
\newcommand{\AU}{\mathcal{AU}}
\newcommand{\tn}[1]{\lVert #1\rVert_{\mathrm{tr}}}
\allowdisplaybreaks[1]
\newcommand{\arxiv}[1]{\href{https://arxiv.org/abs/#1}{\nolinkurl{arXiv:#1}}}

\newcommand{\cK}{\mathcal K}

\begin{document}


\title{Entangled states that remain undistillable under every global unitary}
\author{Nathaniel Johnston}
\affiliation{Department of Mathematics and Computer Science, Mount Allison University, Sackville, New Brunswick, Canada}
\author{Benjamin Lovitz}
\affiliation{Department of Computer Science and Software Engineering, Concordia University, Montreal, Quebec, Canada}
\hypersetup{
    pdfauthor={Nathaniel Johnston and Benjamin Lovitz}
}

\date{December 21, 2026}

\begin{abstract}    
    The existence of bipartite quantum states that have non-positive partial transpose (NPT) and zero distillable entanglement was recently established by Faisal, resolving a major open question in entanglement theory. Here we extend this result to prove that there exist NPT states that are \textit{absolutely undistillable}, meaning that every global unitary conjugate is undistillable. As a corollary, we establish the existence of NPT states with zero distillable secret key, even after arbitrary global unitary conjugation. Such states exist whenever both local dimensions are at least 3. When one local dimension is two, we prove that absolute separability, absolute PPT, and absolute undistillability are all equivalent. In all dimensions, we completely characterize the set of absolutely 1-undistillable states: the states that remain $1$-copy undistillable under any global unitary conjugation.
\end{abstract}

\maketitle
\setcounter{secnumdepth}{2}

\section{Introduction}\label{sec:introduction}

In quantum information theory, the subtle nature of what can and cannot be done with different entangled states is one of the most active areas of research. One of the most remarkable features of quantum entanglement is that some entangled states are undistillable. That is, even if two parties share arbitrarily many copies of such a state, they cannot use local operations and classical communication (LOCC) to obtain an entangled pair of qubits. Entangled states with this property are called \emph{bound entangled}.

The first examples of bound entanglement arose from the observation that every quantum state with positive partial transpose (PPT) is undistillable~\cite{hhh}, together with the existence of entangled PPT states~\cite{Hor97}. For almost three decades, it remained an open question whether or not there exist bound entangled states with non-positive partial transpose (NPT). This question was recently answered in the affirmative by Faisal~\cite{faisal}, who constructed NPT bound entangled Werner states on $\C^n \otimes \C^n$ for every $n \geq 3$.

In this work, we ask whether or not there exist entangled states that remain undistillable even when conjugated by arbitrary \emph{global} unitary operators. Since global unitary operators can trivially generate entanglement (e.g., they can map a separable pure state to a maximally entangled pure state), intuitively it seems as though such states cannot possibly exist. However, we show that such states do indeed exist exactly when both local dimensions are at least $3$. We call states that remain undistillable under every global unitary conjugation \emph{absolutely undistillable}, and we develop an easily testable spectral condition for this property.

Our investigation is motivated in part by the closely related question of whether or not every absolutely PPT state is absolutely separable~\cite{AJR15}. Indeed, the existence of an entangled absolutely PPT state would immediately imply the existence of an entangled absolutely undistillable state. Our results establish the latter phenomenon independently of the answer to the former question, and show that it occurs even among NPT states.

Finally, while some bound entangled states can be used to distill a secret key~\cite{HHHO05}, we show that the NPT states constructed in this work have zero distillable secret key even after arbitrary global unitary conjugation, extending the recent results of~\cite{BHPTW26}. In fact, this remains true even if the parties combine different such states after conjugating each of them by a different global unitary operator.

\section{Notation and Mathematical Preliminaries}\label{sec:prelims}

We only briefly introduce our notation here. For a more thorough introduction to the basics of quantum information theory, the reader is directed to textbooks such as \cite{NC00,Wat18}.

We use the notation $\ket{v} \in A \otimes B = \C^m \otimes \C^n$ to denote a bipartite pure quantum state (unit vector). Its Schmidt rank is denoted by $\SR(\ket{v})$. We use the notation $\rho$ to denote a quantum state (positive semidefinite matrix with trace $1$) on $A \otimes B$, and we denote its eigenvalues by $\lambda_1 \geq \lambda_2 \geq \cdots \geq \lambda_{mn}$. Many of our results will depend only on $\lambda_1$ and $\lambda_{mn}$, so for clarity we define $\lambda_{\textup{max}} := \lambda_1$ and $\lambda_{\textup{min}} := \lambda_{mn}$. We denote the partial transpose of $\rho$ by $\rho^\Gamma$ (we take the convention of transposing on the $A$ subsystem).

We assume throughout that $m,n \geq 2$. We denote the $m \times m$ identity matrix by $I_m$, omitting the subscript when its size is clear from context. We use $X^*$ to denote the adjoint of $X$, and write $X \preceq Y$ whenever $Y - X$ is positive semidefinite.

\subsection{Undistillability}\label{sec:undist}

For a positive integer $k$, a state $\rho$ is called \emph{$k$-undistillable} if no protocol using local operations and classical communication can obtain an entangled two-qubit state from $k$ copies of $\rho$ with nonzero probability \cite{hhh}. Equivalently~\cite{dss,dur},
\begin{equation}\label{eq:dist}
    \bra{v}(\rho^\Gamma)^{\otimes k}\ket{v} \geq 0
\end{equation}
for every pure state $\ket{v}$ of Schmidt rank at most two across the bipartition $A^{\otimes k}:B^{\otimes k}$. A state is called \emph{undistillable} if it is $k$-undistillable for every positive integer $k$.

We use $F_n$ to denote the swap operator on $\C^n \otimes \C^n$. A \emph{Werner state}~\cite{werner} is a state on $\C^n \otimes \C^n$ of the form
\[
    \omega_{n,t} := \frac{I - tF_n}{n^2 - nt}
\]
for some $t \in [-1,1]$. It is known~\cite{werner,dur} that $\omega_{n,t}$ is separable if and only if it is PPT if and only if $t \leq 1/n$. Very recently, it was shown \cite{faisal} that there exist NPT entangled Werner states $\omega_{n,t}$ with $t > 1/n$ that are undistillable.

\subsection{Absolute Separability and Positive Partial Transpose}\label{sec:abs_sep}

A state $\rho$ on $\C^m \otimes \C^n$ is called \emph{absolutely separable} if $U \rho U^*$ is separable for every unitary operator $U$ on $\C^m \otimes \C^n$ \cite{KZ01}. Similarly, it is called \emph{absolutely PPT} if $U \rho U^*$ is PPT for every such unitary operator \cite{Hil07}. We denote the sets of absolutely separable and absolutely PPT states by $\ASep$ and $\APPT$, respectively.

Since two quantum states have the same eigenvalues if and only if they are unitarily equivalent, membership in either of these sets depends only on the eigenvalues of the state. Hildebrand \cite{Hil07} characterized $\APPT$ via a finite collection of linear matrix inequalities in these eigenvalues. Since every separable state is PPT, we have $\ASep \subseteq \APPT$. Furthermore, equality holds whenever $m=2$ or $n=2$~\cite{johnston}, but whether or not equality holds in arbitrary dimensions remains an open question~\cite{AJR15}.

\section{Absolute Undistillability}\label{sec:abs_undist}

We now define the states that we are introducing in this work:

\begin{definition}\label{def:au}
    For a positive integer $k$, we call a state $\rho$ on $A \otimes B$ \emph{absolutely $k$-undistillable} if $U \rho U^*$ is $k$-undistillable for every unitary $U$ on $A \otimes B$. We call it \emph{absolutely undistillable} if $U \rho U^*$ is undistillable for every unitary $U$ on $A \otimes B$.
\end{definition}

We denote the set of absolutely $k$-undistillable states by $\AU_k$ and the set of absolutely undistillable states by $\AU$. Since PPT states are undistillable \cite{hhh}, we see immediately that we have the following chain of inclusions:
\begin{align}\begin{split}\label{eq:asep_hierarchy}
    \ASep \subseteq \APPT & \subseteq \AU = \bigcap_{k=1}^\infty \AU_k
    \\
    & \subseteq \cdots \subseteq \AU_3 \subseteq \AU_2 \subseteq \AU_1.
\end{split}\end{align}

We recall that it is an open problem whether $\ASep = \APPT$ in general, but it is known to hold for qubit-qudit systems. In fact, we prove that all of the above inclusions hold with equality in the qubit-qudit case. In all other cases, we prove that the inclusion $\APPT \subseteq \AU$ is strict.

\subsection{Absolute 1-Undistillability}\label{sec:abs_one_undist}

We start by completely characterizing the set $\AU_1$:

\begin{theorem}\label{thm:au_one}
    A state $\rho$ on $\C^m \otimes \C^n$ is absolutely $1$-undistillable if and only if its eigenvalues satisfy
    \begin{align}\label{eq:au_one}
        \lambda_1 \leq \lambda_{mn-1} + 2\sqrt{\lambda_{mn-2}\lambda_{mn}}.
    \end{align}
\end{theorem}

\begin{proof}
    Our goal is to show that Inequality~\eqref{eq:au_one} is equivalent to $\bra{v}(U\rho U^*)^\Gamma \ket{v} \geq 0$ for all pure states $\ket{v} \in \C^m \otimes \C^n$ with $\SR(\ket{v}) \leq 2$ and all unitary operators $U$.
    
    To this end, notice that
    \[
        \bra{v}(U\rho U^*)^\Gamma \ket{v} = \Tr\big(U\rho U^*(\ketbra{v})^\Gamma\big).
    \]
    Let $\alpha \geq \beta \geq 0$ be the two largest Schmidt coefficients of $\ket{v}$. The eigenvalues of $(\ketbra{v})^\Gamma$ are $\alpha^2 \geq \alpha\beta \geq \beta^2 \geq -\alpha\beta$, and $mn - 4$ zeros \cite[Lemma~1]{JP18}. It then follows from~\cite[Problem~III.6.14]{Bha97} that
    \begin{align*}
        & \min_U\left\{\Tr\big(U\rho U^*(\ketbra{v})^\Gamma\big)\right\} \\
        & \qquad = \lambda_{mn}\alpha^2 + \lambda_{mn-1}\alpha\beta + \lambda_{mn-2}\beta^2 - \lambda_1\alpha\beta.
    \end{align*}
    Setting $x = \beta/\alpha$ then gives
    \begin{align}\begin{split}\label{eq:minU_abs1undist}
        & \frac{1}{\alpha^2}\min_U\left\{\Tr\big(U\rho U^*(\ketbra{v})^\Gamma\big)\right\} \\
        & \qquad = \lambda_{mn} - (\lambda_1 - \lambda_{mn-1})x + \lambda_{mn-2}x^2.
    \end{split}\end{align}
    Since every $x \in [0,1]$ arises from some such pure state $\ket{v}$, and the right-hand side of Equation~\eqref{eq:minU_abs1undist} is nonnegative when $x = 0$, it follows that $\rho$ is absolutely $1$-undistillable if and only if
    \[
        \lambda_1 - \lambda_{mn-1} \leq \inf_{0 < x \leq 1}\!\left(\frac{\lambda_{mn}}{x} + \lambda_{mn-2}x\right) = 2\sqrt{\lambda_{mn-2}\lambda_{mn}},
    \]
    where the equality follows from the AM--GM inequality. Rearranging gives Inequality~\eqref{eq:au_one} and completes the proof.
\end{proof}

To illustrate this result, we present an example that demonstrates what it says about Werner states:

\begin{example}\label{exam:werner_one_undist}
    It is known that, for $n \geq 3$, the Werner state $\omega_{n,t}$ is $1$-undistillable if and only if $t \leq 1/2$ \cite[Sec.~IV]{dur}. We now show that it is \emph{absolutely} $1$-undistillable if and only if $|t| \leq 1/2$.

    The eigenvalues of $\omega_{n,t}$ are $(1-t)/(n^2-nt)$ and $(1+t)/(n^2-nt)$, with multiplicities $n(n+1)/2$ and $n(n-1)/2$, respectively. Since $n \geq 3$, the three smallest eigenvalues coincide, so Inequality~\eqref{eq:au_one} reduces to $1+|t| \leq 3(1-|t|)$, which is equivalent to $|t| \leq 1/2$.
\end{example}

When combined with the main result of~\cite{johnston}, we immediately get the following corollary of Theorem~\ref{thm:au_one} for qubit-qudit systems, which says that the hierarchy of Equation~\eqref{eq:asep_hierarchy} collapses to a single set:

\begin{corollary}\label{cor:au_one}
    When restricted to qubit-qudit states on $\C^2 \otimes \C^n$, the sets $\ASep, \APPT, \AU$ and $\AU_1$ all coincide, and are equal to the set of states whose eigenvalues satisfy the inequality
    \[
        \lambda_1 \leq \lambda_{2n-1} + 2\sqrt{\lambda_{2n-2}\lambda_{2n}}.
    \]
\end{corollary}

In particular, Corollary~\ref{cor:au_one} tells us that every entangled state on $\C^2 \otimes \C^n$ can be transformed into a $1$-distillable state by a global unitary operator. This is true even of PPT entangled states, which are undistillable.

\subsection{Main Results About Absolute Undistillability}\label{sec:abs_undist_main_results}

We now present the first of our two main results, which provides a simple sufficient condition for absolute undistillability:

\begin{theorem}\label{thm:au_from_maxmin}
    Let $m, n \geq 3$ and let $\rho$ be a state on $\C^m \otimes \C^n$. If
    \begin{align}\label{eq:au_from_maxmin}
        \frac{\lambda_{\textup{max}}}{\lambda_{\textup{min}}} \leq 1 + \frac{2.02}{\min\{m,n\} - 1},
    \end{align}
    then $\rho$ is absolutely undistillable.
\end{theorem}

Replacing $2.02$ by $2$ on the right-hand side of Inequality~\eqref{eq:au_from_maxmin} results in a tight sufficient condition for absolute separability~\cite{kondra}. As a result, an immediate corollary of Theorem~\ref{thm:au_from_maxmin} is that entangled absolutely undistillable states exist. Indeed, for any eigenvalue ratio with
\[
    1 + \frac{2}{\min\{m,n\} - 1} < \frac{\lambda_{\textup{max}}}{\lambda_{\textup{min}}} \leq 1 + \frac{2.02}{\min\{m,n\} - 1},
\]
there exists an absolutely undistillable state with that ratio that is not absolutely separable (and thus some unitary conjugate of it that is absolutely undistillable but not separable). The following example goes one step farther by exhibiting an explicit entangled absolutely undistillable state when $m, n \geq 3$.

\begin{example}\label{exam:werner_abs_undist}
    Let $m,n \geq 3$, let $d := \min\{m,n\}$, and define
    \[
        \ket{\psi} := \frac{1}{\sqrt{d}}\left(\sum_{j=1}^d \ket{j} \otimes \ket{j}\right) \quad \text{and} \quad t := \frac{101}{100d+1}.
    \]
    Consider the state
    \[
        \rho := \frac{I - dt(\ketbra{\psi})^\Gamma}{mn - dt}.
    \]
    The largest and smallest eigenvalues of $(\ketbra{\psi})^\Gamma$ are $1/d$ and $-1/d$, respectively, so
    \[
        \frac{\lambda_{\textup{max}}}{\lambda_{\textup{min}}} = \frac{1+t}{1-t} = 1 + \frac{2.02}{d-1}.
    \]
    Thus $\rho$ is absolutely undistillable by Theorem~\ref{thm:au_from_maxmin}. However, since $t > 1/d$, the partial transpose $\rho^\Gamma$ has eigenvalue
    \[
        \frac{1-dt}{mn-dt} < 0,
    \]
    so $\rho$ has non-positive partial transpose and is hence entangled.
\end{example}

Theorem~\ref{thm:au_from_maxmin} allows the ratio $\lambda_{\textup{max}}/\lambda_{\textup{min}}$ to exceed $1$ by a quantity of order $1/\min\{m,n\}$. We also have a result with better asymptotics:

\begin{theorem}\label{thm:au_asymptotic}
    Let $m, n \geq 8$ and let $\rho$ be a state on $\C^m \otimes \C^n$. If
    \begin{equation}\label{eq:au_asymptotic}
        \frac{\lambda_{\textup{max}}}{\lambda_{\textup{min}}} \leq 1 + \frac{1}{\sqrt{5\min\{m,n\}}}\sqrt{1 + \frac{20}{\min\{m,n\} - 1}},
    \end{equation}
    then $\rho$ is absolutely undistillable.
\end{theorem}

In particular, Theorem~\ref{thm:au_asymptotic} is stronger than Theorem~\ref{thm:au_from_maxmin} whenever $m,n \geq 8$. The proofs of Theorems~\ref{thm:au_from_maxmin} and~\ref{thm:au_asymptotic} are provided in Appendices~\ref{sec:app_proof_maxmin} and~\ref{sec:asymptotic}, respectively.

\begin{example}\label{exam:faisal}
    Consider the Werner state
    \[
        \omega_{8,3/23} = \frac{23I - 3F_8}{1448},
    \]
    which was shown to be NPT and undistillable in the first version of~\cite{faisal} and to have zero distillable secret key in~\cite{BHPTW26}. Since
    \[
        \frac{\lambda_{\textup{max}}}{\lambda_{\textup{min}}} = \frac{26}{20} < 1 + \sqrt{\frac{27}{280}},
    \]
    Theorem~\ref{thm:au_asymptotic} tells us that this state is in fact absolutely undistillable.
\end{example}

\section{Distillable Secret Key}\label{sec:secret_key}

Even if Alice and Bob cannot distill entanglement from a state, they may still be able to use it to establish a secret key~\cite{HHHO05}. We denote by $K_D(\rho)$ the supremum of the rates (in secret bits per copy) at which Alice and Bob can distill a secret key from $\rho$ by LOCC, assuming that an eavesdropper holds a purification of $\rho$ and has access to all of their public communication. Since measuring a shared singlet in a common basis and flipping one party's outcome gives Alice and Bob a secret bit, every state $\rho$ with $K_D(\rho)=0$ is undistillable.

It turns out that the states described by Theorems~\ref{thm:au_from_maxmin} and~\ref{thm:au_asymptotic} have zero distillable secret key under every global unitary conjugation. In fact, Alice and Bob cannot distill a secret key even if they combine different such states after conjugating each of them by a different global unitary operator.

\begin{theorem}\label{thm:absolute_zero_key}
    Let $\rho_j$ be a state on $A_j\otimes B_j$ for $1\leq j\leq\ell$, and suppose that each $\rho_j$ satisfies the hypothesis of either Theorem~\ref{thm:au_from_maxmin} or Theorem~\ref{thm:au_asymptotic}. If $U_j$ is any unitary operator on $A_j\otimes B_j$ for each $j$, then
    \begin{equation}\label{eq:absolute_zero_key}
        K_D\left(\bigotimes_{j=1}^{\ell} U_j\rho_j U_j^*\right)=0,
    \end{equation}
    where Alice holds all of the $A_j$ systems and Bob holds all of the $B_j$ systems.
\end{theorem}

\begin{proof}
    Blakaj et al.~\cite[Theorem~1.1 and Proposition~2.3]{BHPTW26} introduced a closed convex family of states $\mathcal Z_{\mathrm{cert}}$ with zero distillable secret key. This family contains all separable states and is closed under tensor products of different members and under local filtering followed by normalization.

    We first observe that the Werner states used in Appendices~\ref{sec:app_proof_maxmin} and~\ref{sec:asymptotic} belong to $\mathcal Z_{\mathrm{cert}}$. Indeed, the four conditions in Equation~(5) of Ref.~\cite{faisal} are precisely the certificate conditions in Equations~(14) and~(15) of Ref.~\cite{BHPTW26}. In the proof of his Theorem~1, Faisal obtains the Werner states in question from states satisfying these conditions by local isometries, twirling, and mixing with separable states~\cite[Lemma~1 and Sec.~VII~C]{faisal}. Each of these operations preserves membership in $\mathcal Z_{\mathrm{cert}}$.

    The proofs of Theorems~\ref{thm:au_from_maxmin} and~\ref{thm:au_asymptotic} show that each $U_j\rho_j U_j^*$ belongs to the closed convex cone $\cK(\omega_j)$ generated by operators of the form
    \[
        (L_A\otimes L_B)\omega_j(L_A\otimes L_B)^*,
    \]
    where $\omega_j$ is one of the above Werner states and $L_A$ and $L_B$ are local linear maps. Normalizing a nonzero sum of such operators gives a convex combination of the normalized nonzero summands. Thus every state in $\cK(\omega_j)$ belongs to $\mathcal Z_{\mathrm{cert}}$ by convexity and closedness. Closure under tensor products completes the proof.
\end{proof}

In fact, we can replace each $U_j\rho_j U_j^*$ in Equation~\eqref{eq:absolute_zero_key} by $\Phi_j(\rho_j)$ for any unital quantum channel $\Phi_j$ on $A_j\otimes B_j$. Indeed, applying such a channel to $\lambda_{\textup{min}}I \preceq \rho \preceq \lambda_{\textup{max}}I$ shows that it cannot increase the ratio of the largest eigenvalue to the smallest.

\section{Conclusions and Open Questions}\label{sec:conclusions}

Our work raises numerous natural questions. For example:

\begin{itemize}
    \item It is well known that, for every positive integer $k$, there exists a $k$-undistillable state that is distillable \cite{watrous04}. Does there similarly exist an absolutely $k$-undistillable state that is distillable? Equivalently, is $\AU \subsetneq \AU_k$ for every positive integer $k$?

    \item In fact, we do not even know if $\AU = \AU_1$. In light of Example~\ref{exam:werner_one_undist}, equality would prove the conjecture \cite{dss,dur} that the Werner state $\omega_{n,t}$ is undistillable whenever $1/n < t \leq 1/2$.

    \item How large can the ratio $\lambda_{\textup{max}} / \lambda_{\textup{min}}$ be while still guaranteeing absolute undistillability? In particular, does there exist a constant $\varepsilon > 0$, independent of $m$ and $n$, such that
    \[
        \frac{\lambda_{\textup{max}}}{\lambda_{\textup{min}}} \leq 1+\varepsilon
    \]
    implies $\rho \in \AU$? By Theorem~\ref{thm:au_one}, the largest such constant for absolute $1$-undistillability is $\varepsilon = 2$.
\end{itemize}

\subsection*{AI Use Disclosure}

The authors used GPT Astra 6.3 to prove the main results. In fact, these results were stumbled upon somewhat accidentally. The first author expected that entangled absolutely undistillable states did not exist, and asked GPT Astra 6.3 to prove this conjecture. This would have implied that $\ASep = \APPT$, thus resolving the central question of \cite{AJR15}. Instead, GPT showed that they do exist. The authors verified and significantly simplified all proofs, and take full responsibility for their correctness.

\subsection*{Acknowledgments}

N.J.\ acknowledges support from NSERC Discovery Grant number RGPIN-2022-04098. B.L. acknowledges support from NSERC Discovery Grant number RGPIN-2026-05413.

\bibliography{ref}

\appendix

\section{Proof of Theorem~\ref{thm:au_from_maxmin}}\label{sec:app_proof_maxmin}

For simplicity, we assume throughout the appendices that $m \leq n$. For a real number $x$, let $x_+ := \max\{x,0\}$. We denote the trace norm of a matrix $X$ by $\tn{X} := \Tr(|X|)$, where $|X| := \sqrt{X^*X}$.

We begin by reducing the proofs of Theorems~\ref{thm:au_from_maxmin} and~\ref{thm:au_asymptotic} to trace norm bounds on certain block positive operators. For a bipartite state $\omega$ acting on $E \otimes F$, where $E$ and $F$ are finite-dimensional complex Hilbert spaces, let $\cK(\omega)$ be the closed convex cone generated by
\[
    (L_A \otimes L_B) \omega (L_A \otimes L_B)^*,
\]
over all linear maps $L_A \colon E \to \C^m$ and $L_B \colon F \to \C^n$. Its dual cone $\cK(\omega)^{\circ}$ consists of the Hermitian matrices $W$ satisfying $\Tr(WX) \geq 0$ for all $X \in \cK(\omega)$.

Suitable choices of $L_A$ and $L_B$ give every rank-one projection onto a product state, so $\cK(\omega)$ contains every separable state. It follows that every $W \in \cK(\omega)^{\circ}$ is \emph{block positive} \cite{SSZ09}, meaning that
\[
    (\bra{v} \otimes \bra{w})W(\ket{v} \otimes \ket{w}) \geq 0
\]
for all $\ket{v} \in \C^m$ and $\ket{w} \in \C^n$.

\begin{lemma}\label{lem:au_from_trace_norm}
    Let $\omega$ be an undistillable state on $E \otimes F$ and suppose that $\tn{W} \leq c$ for every $W \in \cK(\omega)^{\circ}$ with $\Tr(W) = 1$, where $c > 1$. If $\rho$ is a state on $\C^m \otimes \C^n$ whose eigenvalues satisfy
    \begin{equation}\label{eq:center}
        \frac{\lambda_{\textup{max}}}{\lambda_{\textup{min}}} \leq 1 + \frac{2}{c-1},
    \end{equation}
    then $U \rho U^* \in \cK(\omega)$ for every unitary $U$ on $\C^m \otimes \C^n$. In particular, $\rho$ is absolutely undistillable.
\end{lemma}

\begin{proof}
    Fix a unitary $U$ and let $W \in \cK(\omega)^{\circ}$ have $\Tr(W) = 1$. Writing $W = W_+ - W_-$ for the decomposition of $W$ into its positive and negative parts gives
    \[
        \Tr(W_-) = \frac{\tn{W}-1}{2} \leq \frac{c-1}{2}.
    \]
    Since $\lambda_{\textup{min}}I \preceq U \rho U^* \preceq \lambda_{\textup{max}}I$, we have
    \begin{align*}
        \Tr(WU\rho U^*)
        &\geq \lambda_{\textup{min}}\Tr(W_+) - \lambda_{\textup{max}}\Tr(W_-)\\
        &= \lambda_{\textup{min}} - (\lambda_{\textup{max}}-\lambda_{\textup{min}})\Tr(W_-)\\
        &\geq \lambda_{\textup{min}} - \left(\frac{c-1}{2}\right)(\lambda_{\textup{max}}-\lambda_{\textup{min}}) \geq 0,
    \end{align*}
    where the last inequality follows from Inequality~\eqref{eq:center}. It follows by duality that $U \rho U^* \in \cK(\omega)$, which proves the first claim of the lemma.

    To prove the second claim, we note that $\omega$ being undistillable implies that every state in $\cK(\omega)$ is undistillable. Indeed, first suppose that $\sigma \in \cK(\omega)$ is a finite conic combination of the generators of $\cK(\omega)$. For every positive integer $k$, $(\sigma^\Gamma)^{\otimes k}$ is a sum of local congruences of $(\omega^\Gamma)^{\otimes k}$. Since local operators cannot increase Schmidt rank, Inequality~\eqref{eq:dist} holds for $\sigma$. Since the left-hand side of Inequality~\eqref{eq:dist} is continuous in $\sigma$, it is preserved under taking limits and thus holds for every $\sigma \in \cK(\omega)$.
    
    Since $U \rho U^* \in \cK(\omega)$ for all unitaries $U$, $\rho$ is absolutely undistillable, which completes the proof.
\end{proof}

By Lemma~\ref{lem:au_from_trace_norm}, to prove Theorem~\ref{thm:au_from_maxmin} it suffices to find an undistillable state $\omega$ for which every $W \in \cK(\omega)^{\circ}$ with $\Tr(W) = 1$ has
\[
    \tn{W} \leq m - \frac{m-1}{101}.
\]

\subsection{A trace norm bound}\label{sec:tr_norm_bound_bl_pos}

\begin{lemma}\label{lem:trace_norm}
    Let $W$ be a block positive operator on $A \otimes B = \C^m \otimes \C^n$ with $\Tr(W) = 1$. Then
    \begin{equation}\label{eq:basicbound}
        \begin{aligned}
            & \tn{W}^2+(m+1)\big((\tn{W}-m+1)_+^2 - 1\big) \\
            & \qquad \leq \max_{C \succeq 0} \big\{ \Tr(W^{\Gamma}C) : \Tr_A(C) = mI_n \big\}.
        \end{aligned}
    \end{equation}
\end{lemma}

\begin{proof}
    Let $S$ be a Hermitian unitary matrix for which $WS = |W|$ and define
    \[
        X := W^{\Gamma}, \ \ Y := S^{\Gamma}, \ \ \text{and} \ \ W_B := \Tr_A(W).
    \]
    Since partial transposition preserves Hilbert--Schmidt inner products, $\Tr(XY) = \Tr(WS) = \tn{W}$. Writing $S = [S_{i,j}]_{i,j=1}^m$ and $Y = [Y_{i,j}]_{i,j=1}^m$ in $n \times n$ blocks, we have $Y_{i,j} = S_{j,i}$. Also, $Y$ is Hermitian, so $Y^2 \succeq 0$ and
    \[
        \Tr_A(Y^2) = \sum_{i,j}S_{j,i}S_{i,j} = \Tr_A(S^2) = mI_n.
    \]
    Thus $C := Y^2$ is feasible for the maximization in Inequality~\eqref{eq:basicbound}.

    We next bound $\Tr((W+I_m\otimes W_B)S)$. Let $\{\ket{u_i}\}_{i=1}^m$ be a Haar-random orthonormal basis of $\C^m$, and write
    \[
        W = \sum_{i,j=1}^m \ket{u_i}\bra{u_j} \otimes W_{i,j}.
    \]
    Let $\Delta$ be the pinching map that deletes the
    off-diagonal blocks of $W$ in this basis, i.e.,
    \[
        \Delta(W) := \sum_{i=1}^m \ketbra{u_i} \otimes W_{i,i}.
    \]
    By~\cite[Equation~(22)]{kondra},
    \begin{align*}
        \tn{W-\Delta(W)} & \leq \sum_{i \neq j}\tn{W_{i,j}} \\
        & \leq \frac{1}{2}\sum_{i \neq j}\Tr(W_{i,i}+W_{j,j}) = m-1.
    \end{align*}
    For a Haar-random unit vector $\ket{x} \in \C^m$, the second moment formula~\cite[Equation~(7)]{Har13}
    \[
        \mathbb{E}\left[(\ketbra{x})^{\otimes 2}\right] = \frac{I + F_m}{m(m+1)}
    \]
    gives $\mathbb{E}[\Delta(W)] = (W + I_m\otimes W_B)/(m+1)$.
    
    Since $S$ is unitary, trace norm duality gives
    \begin{align}\begin{split}\label{eq:appA_lb}
        & \Tr\big((W+I_m\otimes W_B)S\big) / (m+1) \\
        & \qquad = \mathbb{E}\big[\Tr(\Delta(W)S)\big] \\
        & \qquad = \tn{W} - \mathbb{E}\big[\Tr\big((W-\Delta(W))S\big)\big] \\
        & \qquad \geq \tn{W} - \mathbb{E}\big[\tn{W-\Delta(W)}\big] \\
        & \qquad \geq \tn{W} - m + 1.
    \end{split}\end{align}

    Let $\g \in \C^m$ be a standard complex Gaussian random vector, normalized so that $\mathbb{E}[\g\g^*] = I_m$. For each Hermitian matrix $R$ on $A \otimes B$, define
    \[
        R_{\g} := (\g^* \otimes I_n)R(\g \otimes I_n) \quad \text{and} \quad D_R := R_{\g} - \Tr_A(R).
    \]
    By Wick's formula~\cite[Equation~(9), after rescaling]{Har13} we have $\mathbb{E}[\g\g^* \otimes D_R] = R$ and
    \begin{align}\label{eq:gg_DR2}
        \mathbb{E}\big[\g\g^* \otimes D_R^2\big] & = I_m \otimes \Tr_A(R^2) + R^2 + \big((R^{\Gamma})^2\big)^{\Gamma}.
    \end{align}
    To see Equation~\eqref{eq:gg_DR2}, write $R = [R_{p,q}]_{p,q=1}^m$ in block form, so that
    \[
        D_R = \sum_{p,q}(\overline{g_p}g_q-\delta_{p,q})R_{p,q}.
    \]
    Thus, to compute the $(i,j)$-th block of $\mathbb{E}\big[\g\g^* \otimes D_R^2\big]$, we need to evaluate
    \[
        \mathbb{E}\big[g_i\overline{g_j}(\overline{g_p}g_q-\delta_{p,q})(\overline{g_r}g_s-\delta_{r,s})\big].
    \]
    By Wick's formula, the term containing all six Gaussian variables is a sum over $3! = 6$ pairings of conjugated variables with unconjugated variables. The two pairings in which $\overline{g_p}$ is paired with $g_q$ together contribute
    \[
        \delta_{p,q}\mathbb{E}[g_i\overline{g_j}\overline{g_r}g_s],
    \]
    which is precisely cancelled by the term involving $-\delta_{p,q}$. Similarly, the term involving $-\delta_{r,s}$ cancels the two pairings in which $\overline{g_r}$ is paired with $g_s$. The unique pairing satisfying both conditions is thus subtracted twice, but is added back once by the term involving $\delta_{p,q}\delta_{r,s}$. The three remaining pairings give
    \begin{align*}
        \mathbb{E}\big[g_i\overline{g_j}D_R^2\big] & = \delta_{i,j}\sum_{p,q} R_{p,q}R_{q,p} \\
        & \quad + \sum_k (R_{i,k}R_{k,j} + R_{k,j}R_{i,k}),
    \end{align*}
    which is the $(i,j)$-th block of the right-hand side of Equation~\eqref{eq:gg_DR2}.

    Since $W$ is block positive, $W_{\g} \succeq 0$. Also, $\Tr(W_{\g} L) = \Tr(W(\g\g^*\otimes L))$ for every $n \times n$ matrix $L$. Using Equation~\eqref{eq:gg_DR2} and the fact that $\Tr(W) = 1$ gives
    \begin{align*}
        0 & \leq \mathbb{E}\big[\Tr\big(W_{\g}(D_R-\Tr(WR)I_n)^2\big)\big] \\
        & = \mathbb{E}\big[\Tr(W_{\g}D_R^2)\big] - \Tr(WR)^2 \\
        & = \Tr\big((W+I_m\otimes W_B)R^2\big) \\
        & \qquad + \Tr\big(X(R^{\Gamma})^2\big) - \Tr(WR)^2.
    \end{align*}
    Taking $R = S-tI$, where $t := (\tn{W}-m+1)_+$, and recalling that $S^2 = I$ and $\Tr(XY) = \Tr(WS) = \tn{W}$, we obtain
    \begin{align*}
        0 &\leq (m+1)(1+t^2) + \Tr(XY^2) - \tn{W}^2 \\
        & \qquad - 2t\Tr\big((W+I_m\otimes W_B)S\big) \\
        & \leq (m+1)(1-t^2) + \Tr(XY^2) - \tn{W}^2,
    \end{align*}
    where the last inequality follows from Inequality~\eqref{eq:appA_lb} and the fact that $t(\tn{W}-m+1) = t^2$. The result follows since $C := Y^2$ is feasible in Equation~\eqref{eq:basicbound}.
\end{proof}

\subsection{Finishing the proof}\label{sec:finish_proof_main1}

\begin{proof}[Proof of Theorem~\ref{thm:au_from_maxmin}]
    Let $\omega := \omega_{m,t_m}$, where
    \begin{align*}
        t_m := \frac{m+84}{84m+1}.
    \end{align*}
    Since $-\Tr(F_m\omega) = (mt_m-1)/(m-t_m) = 1/84 < 25/2097$, this state is undistillable by~\cite[Theorem~1 and Table~I]{faisal}.

    Fix $W \in \cK(\omega)^{\circ}$ (so $W$ is block positive) with $\Tr(W) = 1$. We first bound the maximum on the right-hand side of Equation~\eqref{eq:basicbound}. Write any feasible $C$ in its spectral decomposition $C = \sum_j c_j\ketbra{v_j}$, and let $L_j \colon \C^m \to \C^n$ be the linear maps satisfying
    \[
        \sqrt{c_j}\ket{v_j}
        = \sum_{i=1}^m \ket{i} \otimes L_j\ket{i}.
    \]
    Then
    \begin{align*}
        \sum_j L_jL_j^* & = \Tr_A(C) = mI_n \quad \text{and} \\
        C^\Gamma & = \sum_j (I_m \otimes L_j)F_m(I_m \otimes L_j)^*.
    \end{align*}
    In particular, this shows that $mI - t_mC^{\Gamma} \in \cK(\omega)$, so
    \[
        \Tr\big(W(mI - t_mC^{\Gamma})\big) \geq 0,
    \]
    or equivalently $\Tr(W^{\Gamma}C) \leq m/t_m$. If we define $h := \tn{W}$, then we obtain from Lemma~\ref{lem:trace_norm} that
    \begin{equation}\label{eq:quadratic}
        f_m(h) := h^2+(m+1)\big((h-m+1)_+^2 - 1\big) \leq \frac{m}{t_m}.
    \end{equation}

    Define $c := m-(m-1)/101$ and $u := (c-m+1)_+$. Since $m \geq 3$, we have $u \leq 99/101$ and $1-u \leq m-c$. It follows that
    \begin{align*}
        \frac{m^2-f_m(c)}{m(m-1)} & = \frac{(m^2 - c^2) + (m+1)(1 - u^2)}{m(m-1)} \\
        & \leq \frac{m+c+(m+1)(1+u)}{101m} \\
        & \leq \frac{401+201/m}{101^2} \\
        & \leq \frac{468}{101^2} < \frac{4}{87} \\
        & \leq \frac{m+1}{m+84} = \frac{m^2-m/t_m}{m(m-1)}.
    \end{align*}
    Thus $f_m(h) \leq m/t_m < f_m(c)$, so $h < c$ since $f_m$ is increasing on $[0,\infty)$. Since $2/(c-1) = 2.02/(m-1)$, the result follows from Lemma~\ref{lem:au_from_trace_norm}.
\end{proof}

\section{Proof of Theorem~\ref{thm:au_asymptotic}}\label{sec:asymptotic}

\begin{proof}[Proof of Theorem~\ref{thm:au_asymptotic}]
    Let $\omega := \omega_{m,t_m}$, where
    \[
        t_m := \frac{m+19}{19m+1}.
    \]
    Since $m \geq 8$ and
    \[
        -\Tr(F_m\omega) = \frac{mt_m-1}{m-t_m} = \frac{1}{19} < \frac{496}{9313},
    \]
    this state is undistillable by~\cite[Theorem~1 and Table~I]{faisal}.

    Now fix $W \in \cK(\omega)^{\circ}$ with $\Tr(W) = 1$. Defining $f_m$ as in Equation~\eqref{eq:quadratic} and repeating the argument that led to that inequality gives
    \[
        \tn{W}^2 - m - 1 \leq f_m\big(\tn{W}\big) \leq \frac{m}{t_m}.
    \]
    Let $x := 20m/(m+19)$ and note that $x \leq m-1$ since $m \geq 8$. It follows that
    \begin{align*}
        \tn{W}^2 & \leq m+1+\frac{m}{t_m} \\
        & = 1 + \frac{20m(m+1)}{m+19} \\
        & = 1 + 2x + (m-1)x \\
        & \leq \big(1+\sqrt{(m-1)x}\big)^2.
    \end{align*}
    Applying Lemma~\ref{lem:au_from_trace_norm} with $c = 1+\sqrt{(m-1)x}$ completes the proof, since
    \[
        \frac{2}{c-1} = \frac{1}{\sqrt{5m}}\sqrt{1+\frac{20}{m-1}}.
    \]
\end{proof}

\end{document}